\documentclass[conference]{IEEEtran}
\IEEEoverridecommandlockouts

\usepackage{cite}
\usepackage{amsmath,amssymb,amsfonts}
\usepackage{graphicx}
\usepackage{textcomp}
\usepackage{xcolor}
\IfFileExists{url.sty}{\usepackage{url}}{}
\ExplSyntaxOn
\clist_map_inline:nn { \abstract, \IEEEkeywords }
  {
    \tl_set:No \l_tmpa_tl { #1 }
    \tl_replace_once:Nnn \l_tmpa_tl { - - - } { . \nobreakspace }
    \cs_set:Npx #1 { \exp_not:V \l_tmpa_tl }
  }

\seq_new:N \l__gridsfm_url_segments_seq
\tl_new:N \l__gridsfm_url_str_tl
\ProvideDocumentCommand \url { m }
  {
    \group_begin:
    \tl_set:Nx \l__gridsfm_url_str_tl { \tl_to_str:n { #1 } }
    \exp_args:NNnV \seq_set_split:Nnn \l__gridsfm_url_segments_seq
      { / } \l__gridsfm_url_str_tl
    \seq_use:Nn \l__gridsfm_url_segments_seq { / \allowbreak }
    \group_end:
  }
\ExplSyntaxOff

\begin{document}

\title{Physics-Aware Evaluation of GridSFM for Post-Contingency AC Optimal Power Flow}
\author{\IEEEauthorblockN{Satyaki Banik}
\IEEEauthorblockA{
satyaki.banik.bd@gmail.com}}

\maketitle

\begin{abstract}
Repeated AC optimal power flow (AC-OPF) solves can slow contingency screening. GridSFM (Grid Small Foundation Model), a pretrained neural model from Microsoft Research, estimates post-outage voltages, generator dispatch, and branch flows from network topology and loading conditions. It also assigns a feasibility score. In this paper, GridSFM-Open v1.1 was evaluated on 899 single branch or generator outages in a 500-bus test system. Predictions were compared with AC-OPF results obtained using PowerModels.jl and Ipopt. A reference solution was accepted if a nonempty solution was returned with a feasible-point, optimal, locally solved, or almost locally solved status. The predicted operating points were independently checked for AC power balance and compliance with operating limits. For the 780 outages marked feasible by GridSFM for which the solver returned an accepted solution, the mean absolute percentage error in generation cost was 0.98\%. Each of those predictions had an active-power mismatch above 10 MW at one or more buses and a reactive-power mismatch above 10 MVAr at one or more buses. At the default score threshold, 112 of the 114 outages without an accepted AC-OPF solution were marked feasible by GridSFM. In 110 of those 114 outages, at least one island was found to be unable to balance active power within its generation limits. The median ratio of AC-OPF solve time to GridSFM prediction time was 3.75. Verification and repair times were not measured. The study recommends that the predicted voltages and dispatch be checked against the post-outage AC power-balance equations and operating limits before a GridSFM prediction is used to rule out an outage for further analysis.
\end{abstract}


\section{Introduction}

In N-1 contingency analysis, the system is assessed after the loss of a single branch or generator. An AC power flow can identify post-outage voltage violations and branch overloads. AC optimal power flow (AC-OPF) is used to seek a least-cost redispatch that satisfies power balance and operating limits. Repeated AC-OPF solves can slow screening when many outages must be assessed.

GridSFM (Grid Small Foundation Model) is a pretrained neural model developed by Microsoft Research for approximating AC-OPF solutions. Given the post-outage network topology and loading conditions, bus voltages, generator dispatch, branch flows, and a feasibility score can be obtained without running an AC-OPF solver for each prediction~\cite{yang2026gridsfm}. These outputs can be used to prioritize outages for further analysis or to initialize a solver.

However, in a recent evaluation on synthetic Texas and South Carolina grids, substantial power mismatches were found even when generation costs were estimated accurately~\cite{kemabonta2026benchmarking}. These findings warrant caution when a predicted operating point is used for screening. Agreement with an AC-OPF reference cost, agreement with the solver outcome, and compliance with the AC equations and operating limits are assessed separately in this study.

\subsection{Contributions}
\begin{itemize}
    \item Benchmark of GridSFM-Open v1.1 against PowerModels.jl and Ipopt for 899 single branch or generator outages on a 500-bus network, covering prediction errors, feasibility scores, and runtimes.
    \item Independent checks of predicted branch flows, bus power balance, and operating limits using the original network data.
    \item Diagnosis of cases without an accepted AC-OPF solution using island demand and generation limits, supplemented by reruns with selected limits relaxed.
\end{itemize}

\section{Methodology}
\label{sec:methodology}

\begin{figure}[t]
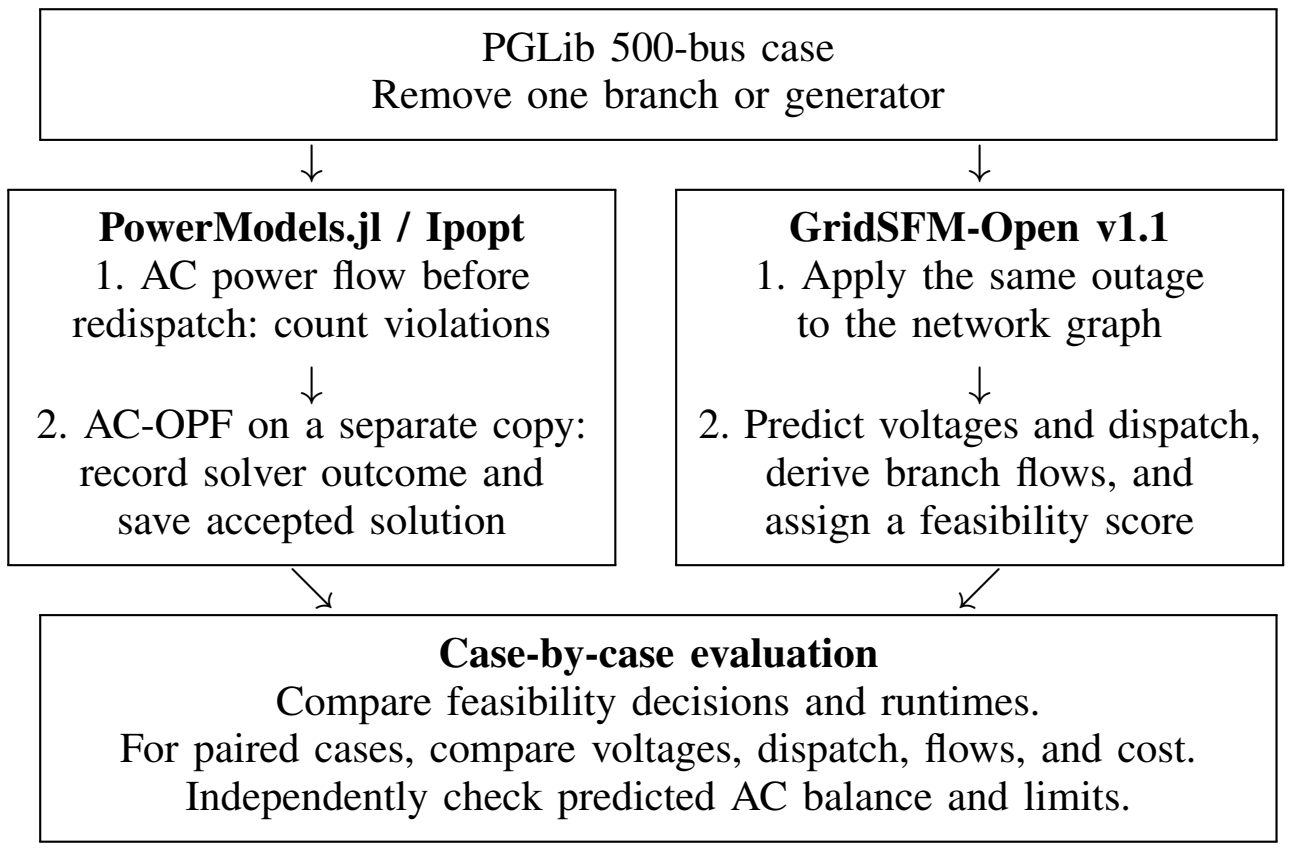

\centering
\footnotesize
\setlength{\fboxsep}{4pt}
\begin{tabular}{@{}c@{\hspace{0.025\columnwidth}}c@{}}
\multicolumn{2}{c}{\fbox{\parbox{0.89\columnwidth}{\centering
PGLib 500-bus case\\Remove one branch or generator}}} \\
$\downarrow$ & $\downarrow$ \\
\fbox{\parbox[c]{0.42\columnwidth}{\centering
\textbf{PowerModels.jl / Ipopt}\\
1. AC power flow before\\redispatch: count violations\\[2pt]
$\downarrow$\\[-1pt]
2. AC-OPF on a separate copy:\\record solver outcome and\\save accepted solution}}
&
\fbox{\parbox[c]{0.42\columnwidth}{\centering
\textbf{GridSFM-Open v1.1}\\
1. Apply the same outage\\to the network graph\\[2pt]
$\downarrow$\\[-1pt]
2. Predict voltages and dispatch,\\derive branch flows, and\\assign a feasibility score}} \\
$\searrow$ & $\swarrow$ \\
\multicolumn{2}{c}{\fbox{\parbox{0.89\columnwidth}{\centering
\textbf{Case-by-case evaluation}\\
Compare feasibility decisions and runtimes.\\
For paired cases, compare voltages, dispatch, flows, and cost.\\
Independently check predicted AC balance and limits.}}}
\end{tabular}
\caption{Workflow for each N-1 outage. The PowerModels power flow is used to count violations. The separate AC-OPF provides the reference for comparison with GridSFM.}
\label{fig:methodology_flow}
\end{figure}

The runs and comparisons performed for each outage are summarized in Fig.~\ref{fig:methodology_flow}.

\subsection{GridSFM Inputs and Outputs}

The released GridSFM-Open v1.1 checkpoint is used~\cite{microsoft2026checkpoint}. The model reads the post-outage network as a graph of buses, generators, loads, shunts, lines, and transformers. Its inputs include electrical parameters, equipment limits, and generator cost coefficients. Before making a prediction, the model builds additional inputs that describe branches and cycles in the network. It uses a DC power-flow estimate in its voltage-angle calculation.

For each outage, GridSFM returns bus voltage magnitudes $\hat V_i$, voltage angles $\hat\theta_i$, and generator outputs $(\hat P_g,\hat Q_g)$. It also returns a single feasibility score $p$ between zero and one. The model keeps predicted voltages and generator outputs within their individual limits. It calculates flows at both ends of each branch from the predicted voltages using the AC $\pi$-model. Bus power balance depends on how those flows match the predicted generation, demand, and shunt injections. The model does not impose that match. Voltage magnitudes and powers use per-unit values, with a 100 MVA base. Angles use radians in the calculations.

\subsection{Outage Cases and Reference Solutions}

The 500-bus case is taken from PGLib-OPF v23.07~\cite{pglib2019benchmark,pglib2023case500}. This synthetic network was developed for Challenge 1 of the ARPA-E Grid Optimization Competition~\cite{pglib2023case500,birchfield2017synthetic}. Each outage starts from the same base case and removes one in-service line, transformer, or generator. Demand and all other case parameters stay fixed. The same element is removed from the GridSFM network. Buses, generators, and branches are matched using PowerModels IDs, and all outage IDs are checked for completeness. When the two network representations list the same branch in opposite directions, the terminal flow pairs are swapped before comparison. Any prediction failures are retained in the case records and omitted from statistics that require a prediction.

For each outage, an AC power flow and an AC-OPF are run in PowerModels.jl~\cite{coffrin2018powermodels} with Ipopt~\cite{wachter2006ipopt}. Each run has a default CPU time limit of 60 s. Voltage violations and branch overloads are counted from the post-outage power flow before redispatch. The total number of pre-redispatch violations is used as a simple measure of outage severity. To compare results across less and more severe cases, outages are grouped into three bands: up to five violations, six to seven, and eight or more. These cutoffs are used only to summarize the benchmark results. The AC-OPF minimizes generation cost subject to active and reactive bus balance, generator limits, voltage limits, branch angle-difference limits, and branch MVA ratings.

For this benchmark, an accepted reference is defined as a nonempty AC-OPF solution for which the solver either flags the returned operating point as feasible (primal status) or reports an optimal, locally solved, or almost locally solved termination status. All other runs are recorded as reference failures, with their solver statuses and errors retained. A local infeasibility status, solver restoration failure, or timeout leaves open the possibility of another feasible solution. An accepted local solution is used as the reference dispatch and cost. The complete, finite bus, generator, and branch results for accepted runs are exported and checked independently.

\subsection{Errors in Dispatch, Voltages, Flows, and Cost}

For each outage, the difference $e_k$ between the prediction and reference is calculated for each of $n$ matched buses, generators, or branch terminals. The reported measures are mean absolute error (MAE), root mean square error (RMSE), and maximum absolute error.
\begin{align}
\mathrm{MAE} &= \frac{1}{n}\sum_{k=1}^{n}|e_k|,\\
\mathrm{RMSE} &= \sqrt{\frac{1}{n}\sum_{k=1}^{n}e_k^2},\\
E_{\max} &= \max_k |e_k|.
\end{align}
MAE describes the typical size of an error across the network, while RMSE gives more weight to large errors. The maximum shows the largest error in each case. These measures are applied to bus voltage magnitudes and angles, generator MW and MVAr outputs, and branch MW and MVAr flows at both ends. To compare generators with different operating ranges, each error is divided by the difference between the corresponding maximum and minimum $P$ or $Q$ limits before the normalized RMSE is calculated. When the two limits are equal, the output is fixed and the range is zero, so that generator is omitted from the normalized calculation for that quantity. Branch comparisons use the larger terminal MVA magnitude. Loading is the larger terminal MVA magnitude expressed as a percentage of the positive branch rating. Loading errors are reported in percentage points.

Voltage angles are aligned by subtracting each solution's angle at the same reference bus. The comparison is also repeated with a separate reference in each island, and angle differences are wrapped to $[-\pi,\pi]$. Within each island, a reference bus is selected if available, followed in order of preference by a bus with a surviving generator and the bus with the smallest ID.

Predicted cost is calculated from the model's per-unit cost coefficients for in-service generators.
\begin{equation}
\hat C=\sum_g \left(c_{2,g}\hat P_g^2+c_{1,g}\hat P_g+c_{0,g}\right).
\end{equation}
For nonzero reference costs, $\hat C-C^{\mathrm{ref}}$ is divided by $|C^{\mathrm{ref}}|$ and multiplied by 100. Both the signed and absolute percentage differences are reported. The detailed comparisons use cases with an accepted solver result that GridSFM also marked feasible. State and flow comparisons use the saved reference values, and costs from intermediate solver iterates are excluded.

\subsection{Independent AC Feasibility Check}

Branch flows are recalculated in double precision from the network data read by PowerModels. The branch model is the PowerModels $\pi$ equivalent with a complex tap at the from end and separate shunt admittances at each terminal~\cite{powermodelsbranchmodel}. The complex voltage $u_i=\hat V_i\exp(\mathrm{j}\hat\theta_i)$ is formed from the predicted voltage magnitude and angle. For each surviving branch, let $y_{ij}=1/(r_{ij}+\mathrm{j}x_{ij})$ be the series admittance and $t_{ij}=\tau_{ij}\exp(\mathrm{j}\phi_{ij})$ the complex tap. The terms $y^{\mathrm{sh}}_{ij,f}$ and $y^{\mathrm{sh}}_{ij,t}$ are the terminal shunt admittances. The terminal admittances are obtained from this circuit model, and the terminal powers follow from $S=uI^*$, with current positive into the branch.
\begin{align}
Y_{ff}&=(y_{ij}+y^{\mathrm{sh}}_{ij,f})/|t_{ij}|^2,&
Y_{ft}&=-y_{ij}/t_{ij}^{*},\\
Y_{tt}&=y_{ij}+y^{\mathrm{sh}}_{ij,t},&
Y_{tf}&=-y_{ij}/t_{ij},\\
S_{ij}&=u_i(Y_{ff}u_i+Y_{ft}u_j)^{*},\\
S_{ji}&=u_j(Y_{tf}u_i+Y_{tt}u_j)^{*}.
\end{align}
Recalculated MW and MVAr flows are compared with the stored flows at both ends, and the largest difference is reported. The same calculation is applied to the accepted PowerModels results to check units, branch orientation, and network parameters.

At each bus, the sum of outgoing branch flows is compared with net injection. Let $\mathcal G_i$ be the in-service generators at bus $i$, $P_i^d$ and $Q_i^d$ its demand, and $G_i$ and $B_i$ its total shunt conductance and susceptance. With branch flows positive out of the bus, the power mismatches are
\begin{align}
r_i^P &= \sum_j P_{ij}
        -\left(\sum_{g\in\mathcal G_i}\hat P_g-P_i^d-G_i\hat V_i^2\right),\\
r_i^Q &= \sum_j Q_{ij}
        -\left(\sum_{g\in\mathcal G_i}\hat Q_g-Q_i^d+B_i\hat V_i^2\right).
\end{align}
The mean absolute, root mean square, and largest absolute mismatch are reported for each case. The original generator $P$ and $Q$ limits, voltage limits, branch angle-difference limits, and thermal ratings are checked. For a quantity $x$ with bounds $[\ell,h]$, the amount outside the bounds is $\max(0,\ell-x,x-h)$. A branch overload is the amount by which the larger terminal MVA flow exceeds the rating. Elements that exceed the applicable tolerance are counted, and the magnitude of each exceedance is recorded.

A prediction passes when every check is within tolerance. A tolerance of $10^{-4}$ pu is used for power balance, and $10^{-5}$ is used in the applicable per-unit or radian units for limit violations. To allow for rounding in the model's single-precision calculation, a tolerance of $10^{-3}$ pu is used for the difference between stored and recalculated flows. The balance check is also repeated with tolerances ranging from 0.01 to 10 MW for active power and 0.01 to 10 MVAr for reactive power. The checks are reported for cases accepted by both methods and for cases without an accepted reference solution.

\subsection{Evaluation of the Feasibility Score}

GridSFM marks an outage feasible when $p\geq0.5$. This decision is compared with the reference solver outcome. A case is labeled \emph{false feasible} when GridSFM marks it feasible and PowerModels returns no accepted solution. The counts for all four decision outcomes are reported. The fraction of reference failures correctly flagged is specificity. The fraction of accepted solutions correctly identified is recall. Precision is the share of cases marked feasible that have an accepted solution. Overall agreement, the average of recall and specificity (balanced accuracy), and the F1 score, which combines precision and recall, are also reported. The area under the receiver operating characteristic curve (ROC AUC) and average precision summarize how well the scores rank cases across decision thresholds.

A model that gives a group of cases a 90\% feasibility score should have an accepted solution for roughly 90\% of those cases if its scores are well calibrated to the reference. Average scores are compared with observed acceptance rates in ten equal-width score ranges. Expected calibration error averages the absolute differences, weighting each range by its case count. The Brier score~\cite{brier1950verification} is also calculated as the mean squared difference between $p$ and the reference outcome (1 for accepted, 0 otherwise). The baseline gives every case the overall acceptance rate $\bar y$, with error $\bar y(1-\bar y)$. Brier skill measures the fractional reduction in error relative to that baseline where it is nonzero. Thresholds from 0 to 1 are tested in steps of 0.01 to determine how the decisions change across this set of cases.

\subsection{Diagnosing Outages Without a Reference Solution}

Islands are identified using the surviving branches and generators. For each island, demand, including voltage-dependent shunts, is compared with the available generation ranges. An island cannot achieve active power balance if its maximum generation falls below the minimum power it needs. It also cannot balance if the generators at their combined minimum produce more than the island can absorb through demand and losses. An upper bound on real-power losses is calculated using branch resistance, thermal ratings, voltage lower bounds, transformer taps, and positive terminal shunt conductance. Where there is no finite loss bound, that test for excess minimum generation is inconclusive.

Selected cases are also rerun with relaxed limits to determine which changes allow the solver to find a solution. For cases previously solved by relaxing generator limits, the active- and reactive-power limits are relaxed separately. Each change is tested with the original voltage and thermal limits and again with those limits relaxed. The follow-up solves use a default 45 s CPU limit. For ambiguous cases, stricter follow-up runs are made, solver statuses are recorded, and violations of the modified limits are measured independently. A successful rerun shows that the change was sufficient for the modified problem. That evidence is reported separately from the island checks under the original limits.

\subsection{Timing}

Elapsed wall-clock time is recorded for each PowerModels power-flow and AC-OPF call. GridSFM predictions are timed individually on CPU after the model is loaded and the outage case is built. This includes the model's own graph copying, topology preparation, prediction, and conversion of outputs to CPU values. The model reuses cached topology data across calls. The timing excludes comparisons and AC feasibility checks.

For each case with both times available and positive, the AC-OPF time is divided by the GridSFM prediction time. The mean, median, and 95th percentile of the call times are reported, and speedups are summarized by outage type. Solver runs that hit the time limit are retained and identified in the results.

\section{Results}
\label{sec:results}

\subsection{Outage Counts and Solver Outcomes}

Of the 899 outages, 728 were branch outages and 171 were generator outages. PowerModels returned an accepted AC-OPF solution for 785 cases (87.32\%), including 614 branch outages and all 171 generator outages. The other 114 were branch outages. Ipopt reported local infeasibility for 108 cases, reached the time limit for four, and returned \texttt{OTHER\_ERROR} for two.

\begin{figure*}[t]
\centering
\includegraphics[width=0.88\textwidth]{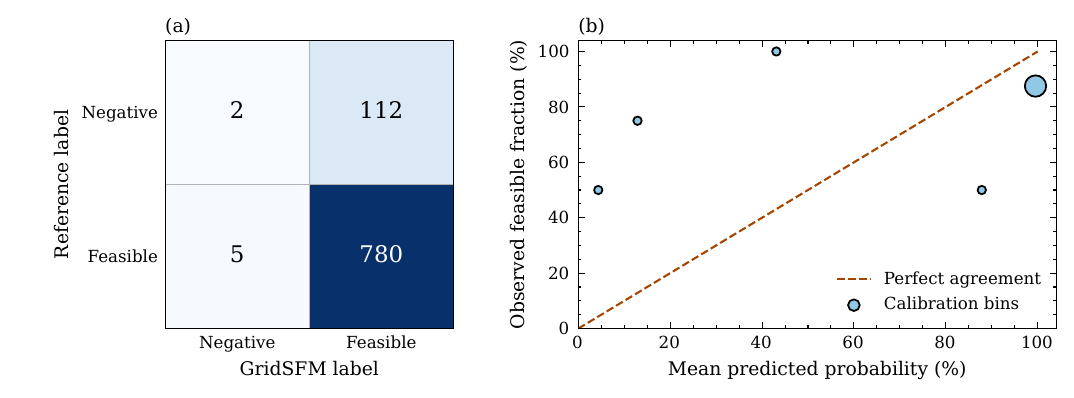}
\caption{Feasibility score evaluation for 899 outages. (a) Confusion matrix at the default threshold. A negative reference label indicates that no AC-OPF solution was accepted. (b) Predicted feasibility scores and observed solver acceptance. Larger markers represent more outages in a score range. The dashed line indicates perfect agreement between predicted and observed rates.}
\label{fig:classification}
\end{figure*}

Figure~\ref{fig:classification}(a) shows the confusion matrix. At the default threshold of 0.5, GridSFM marked 892 outages feasible. Of the 785 cases with an accepted reference, GridSFM marked 780 feasible and five infeasible. Of the 114 reference failures, it marked 112 feasible and two infeasible. The 780 cases that both methods accepted are used for the detailed cost, state, and flow comparisons. The predicted operating points are also checked for all 114 reference failures.

\subsection{How Well the Score Flags Difficult Cases}

GridSFM flagged only two of the 114 reference failures (1.75\% specificity). It missed the other 112 (98.25\%). It correctly marked 99.36\% of accepted reference cases as feasible, and 87.44\% of cases it marked feasible had an accepted reference. The F1 score was 0.9302 and balanced accuracy was 50.56\%. Overall agreement was 86.99\%. A rule that marked every outage feasible would agree with the reference in 87.32\% of cases.

The ROC AUC indicated some ability to rank outages by solver outcome. Average precision was high for the feasible class, which was also the majority class. Most scores were close to one, even though the observed acceptance rate for those cases was appreciably lower (Fig.~\ref{fig:classification}(b)). This gap shows that the scores were overconfident. The Brier score measures the mean squared error of the probabilities, with lower values indicating better predictions. Brier skill measures the improvement in that error relative to assigning every outage the overall solver acceptance rate. The negative Brier skill means GridSFM performed worse than that baseline. The calibration error also indicated a substantial gap between the predicted and observed acceptance rates across score ranges.

Raising the threshold to 0.99 flagged 26.32\% of reference failures. It still missed 84 of them and reduced the fraction of accepted references correctly identified to 95.16\%. This comparison uses the same outages as the default threshold. Choosing an operating threshold would require a separate set of cases.

\subsection{Errors in Generation Cost and the Operating Point}

\begin{figure}[t]
\centering
\includegraphics[width=\columnwidth]{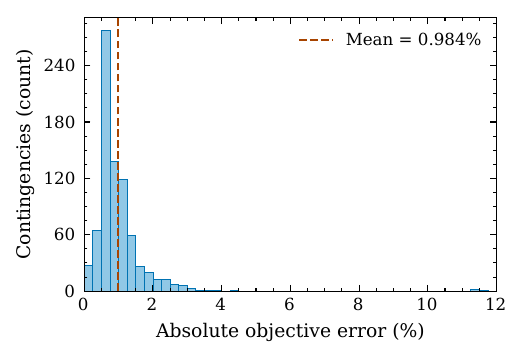}
\caption{Absolute generation-cost errors for the 780 cases accepted by both methods.}
\label{fig:objective}
\end{figure}

Among the 780 cases that both methods accepted, the absolute generation-cost error averaged 0.9839\%. The median was 0.7804\%, and the 95th percentile was 2.1479\%. The error was within 1\% in 65.0\% of cases and within 2\% in 93.72\% (Fig.~\ref{fig:objective}). The signed difference averaged $-0.9517$\%, meaning that GridSFM generally estimated a lower cost.

Table~\ref{tab:accuracy} shows average absolute errors. Using a separate angle reference for each island changed the mean voltage-angle error from 1.056 to 1.055 degrees.

\begin{table}[t]
\caption{Operating-point errors for the 780 cases accepted by both methods}
\label{tab:accuracy}
\centering
\begin{tabular}{lr}
\hline
Quantity & Mean per-case MAE \\
\hline
Voltage magnitude & 0.002224 pu \\
Voltage angle (aligned) & 1.056 degrees \\
Generator active power & 1.020 MW \\
Generator reactive power & 5.002 MVAr \\
Directional branch active power & 11.35 MW \\
Directional branch reactive power & 6.409 MVAr \\
Larger terminal MVA & 11.20 MVA \\
Branch loading & 2.632 percentage points \\
\hline
\end{tabular}
\end{table}

Some branches had much larger errors than the network average. The mean absolute active-flow errors on branches 59 and 408 were 120.84 MW and 113.84 MW, respectively. Both branches have reactance near 0.001 pu. Across the 780 cases, total predicted generation averaged 83.61 MW below and 60.15 MVAr above the reference. Recalculated real-power losses averaged 41.59 MW above the reference.

\subsection{Bus Power Balance and Operating Limits}

\begin{figure*}[t]
\centering
\includegraphics[width=0.88\textwidth]{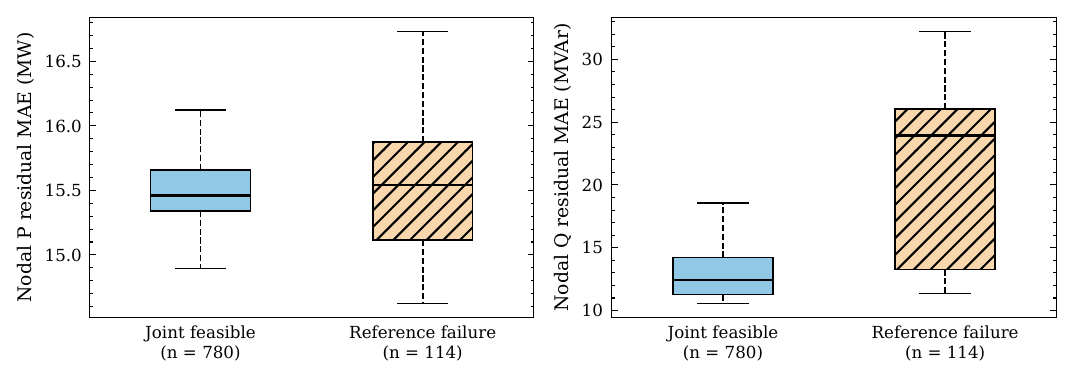}
\caption{Mean absolute bus power mismatch per case. The plots omit outlier markers for readability. The numerical summaries include every case.}
\label{fig:balance}
\end{figure*}

All 780 predictions in the comparison failed the independent AC check. The mean absolute bus mismatches averaged 15.58 MW and 13.35 MVAr per case. The largest bus mismatches averaged 118.8 MW and 145.0 MVAr per case. The mismatches were greater among the 114 reference failures (Table~\ref{tab:physical_audit} and Fig.~\ref{fig:balance}). In every case in both groups, at least one bus had an active mismatch above 10 MW and at least one had a reactive mismatch above 10 MVAr. Those were the largest tolerances tested.

\begin{table}[t]
\caption{Independent checks of GridSFM operating points}
\label{tab:physical_audit}
\centering
\small
\begin{tabular}{lrr}
\hline
Metric & \shortstack{Both\\accepted} & \shortstack{Reference\\failed} \\
\hline
Cases & 780 & 114 \\
Mean abs. P mismatch (MW) & 15.58 & 16.76 \\
Mean abs. Q mismatch (MVAr) & 13.35 & 28.86 \\
Mean max. P mismatch (MW) & 118.8 & 195.7 \\
Mean max. Q mismatch (MVAr) & 145.0 & 442.9 \\
Cases with thermal violations & 772 & 110 \\
Cases outside generator P limits & 0 & 0 \\
Cases outside generator Q limits & 0 & 0 \\
Cases with voltage violations & 0 & 0 \\
Cases with angle violations & 0 & 0 \\
Cases passing all audit checks & 0 & 0 \\
\hline
\end{tabular}
\end{table}

Branch overloads occurred in 772 of the 780 cases that both methods accepted and in 110 of the 114 reference failures. In both groups, predicted generator outputs, voltages, and branch angle differences stayed within their limits at the stated tolerances.

Of the 112 reference failures that GridSFM marked feasible, all failed both active and reactive power balance. Of these cases, 108 had branch overloads and 108 had an island with incompatible demand and generation limits. The two groups can overlap. Recalculated GridSFM flows differed from the stored flows by at most 0.02508 MW or MVAr, within the flow-check tolerance of 0.1 MW or MVAr. The bus mismatches were much larger than these flow differences.

All 785 accepted PowerModels solutions were checked using the same calculation. The largest active and reactive bus mismatches were $2.80\times10^{-8}$ MW and $2.33\times10^{-7}$ MVAr. The largest branch-flow difference was $9.36\times10^{-11}$ MW or MVAr. This agreement supports the units, network parameters, and branch directions used in the check.

\subsubsection{Diagnosis of Reference Solver Failures}

\begin{figure}[t]
\centering
\includegraphics[width=0.8\columnwidth]{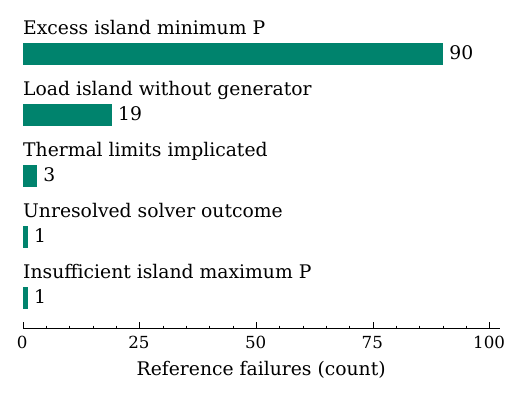}
\caption{Main findings for the 114 reference failures. The thermal-limit findings come from reruns with relaxed limits.}
\label{fig:diagnoses}
\end{figure}

Island checks explained 110 of the 114 reference failures. In 90 cases, the island could not absorb the output of generators at their minimums. In 19 cases, an island had load and no generator. These outages stranded between 14.2 and 157.1 MW of demand. In one case, generation at its maximum was too low. Tests with relaxed limits pointed to thermal ratings in three cases. One case remained unresolved (Fig.~\ref{fig:diagnoses}). The island checks explained all four timeouts and the solver restoration failure for outage 521. The unresolved case was outage 261.

Relaxing generator limits had previously allowed the solver to find solutions for 86 cases. In follow-up tests, solutions were obtained for 85 of those cases by relaxing only the active-power limits, with the original voltage limits and thermal ratings in place. Branch outage 432 required relaxing both active and reactive limits. It isolates bus 330, where demand is 28.607 MW and 6.953 MVAr and the generators can supply at most 4 MW and 1.864 MVAr. Relaxing only reactive-power limits resolved none of the 86 cases. The reruns show which changes allowed the solver to find a solution under modified limits.

\subsection{Elapsed Time}

\begin{figure}[t]
\centering
\includegraphics[width=\columnwidth]{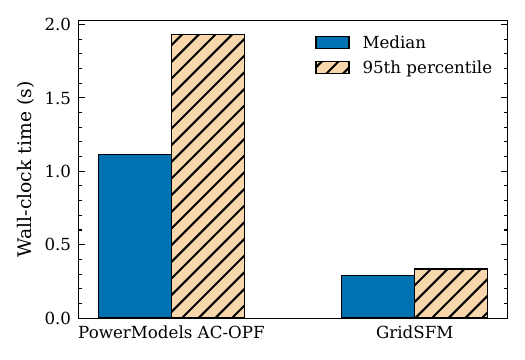}
\caption{Median and 95th-percentile elapsed time per outage for 899 cases.}
\label{fig:runtime}
\end{figure}

The median GridSFM prediction took 0.2887 s, compared with 1.1143 s for the AC-OPF solve. The 95th-percentile times were 0.3340 s and 1.9295 s, respectively (Fig.~\ref{fig:runtime}). Mean times were 0.2998 s for GridSFM and 1.5348 s for AC-OPF. Total measured times were 269.54 s and 1379.81 s, respectively.

The median ratio of AC-OPF time to prediction time was $3.75\times$, and the mean ratio was $5.22\times$. The longest AC-OPF run took 62.90 s. Large ratios for cases that reached the time limit raised the mean. These timings cover the prediction and reference calls. Time to check and repair predictions was outside the measurement.

\subsection{Results by Outage Type and Severity}

GridSFM agreed with the reference for 84.07\% of branch outages and 99.42\% of generator outages. Every generator outage had an accepted reference solution, so this set provides no measure of how well GridSFM flags generator outages that lack a solution. Specificity and ROC AUC therefore cannot be calculated for that group. Median speedups were $3.89\times$ for branch outages and $3.32\times$ for generator outages.

The post-outage power flow showed up to five voltage violations and overloads in 559 cases, six to seven in 255 cases, and at least eight in 85 cases. Agreement between GridSFM and the AC-OPF outcome declined from 90.52\% to 84.31\% and 71.76\% across those groups. Among cases that both methods accepted in each group, mean absolute cost error increased from 0.9184\% to 1.0778\% and 1.2029\%. These comparisons describe how performance varied with the number of observed violations in this system.

\section{Discussion}
\label{sec:discussion}

\subsection{Accuracy and AC Feasibility}

GridSFM estimated generation costs closely for the 780 cases with an accepted reference that the model also marked feasible. This group excluded five accepted solutions marked infeasible by GridSFM and all 114 cases without an accepted reference. The cost and operating-point errors therefore apply to the paired cases. In those cases, the generally lower predicted costs were accompanied by lower active generation, higher recalculated losses, and failed bus power balance. A cost advantage could only be established for a dispatch that satisfies the AC equations and operating limits.

GridSFM enforces individual generator and voltage limits and uses the AC branch equations to calculate flows. Bus power balance also requires the predicted generation, demand, shunt injections, and branch flows to agree at each bus. All paired predictions failed that check even with tolerances of 10 MW and 10 MVAr. The flow errors on branches 59 and 408 also illustrate how small angle differences can produce large errors on low-reactance branches. For this reason, the largest local flow and balance errors should be examined alongside network averages.

The independent checks cover steady-state AC equations and operating limits at the stated tolerances. Transient stability, frequency response, and protection are outside their scope. A failed check identifies a violation in the predicted point. Whether a different feasible operating point exists is a separate question.

\subsection{Screening Decisions and Benchmark Limits}
\label{sec:limitations}

The default score flagged very few outages without an accepted reference. Raising the threshold caught more of these outages and also flagged more cases with accepted solutions. Both missed cases and additional solver calls should be counted when a screening threshold is evaluated. Here, score statistics and candidate thresholds were evaluated on the same outages, and all reference failures occurred among branch outages. The operating threshold and probability calibration should be tested on a separate set with a wider range of outage types, load levels, and island configurations.

The classification results also depend on the reference solver, its starting point, and the acceptance rule. An accepted local solution provides one dispatch and cost for comparison. When no solution is accepted, an island whose generator limits cannot cover its demand or absorb its minimum output provides independent evidence of infeasibility. Reruns with relaxed thermal limits describe a modified problem, and one outage remained unresolved under the original limits.

The benchmark covers single outages on one 500-bus network at one set of demands and parameters. Bhan et al.\ report using the same network topology in GridSFM pretraining~\cite{bhan2026gridsfm}. It is unknown whether the released v1.1 checkpoint was trained on the specific outages tested here. Performance on other networks, load patterns, multiple outages, and operational policies remains to be evaluated.

\subsection{Further Testing and Model Improvements}

For screening, island demand and generation capability could be checked first, followed by independent checks of bus balance and operating limits for predicted operating points. Cases with failed checks or inconclusive results would be referred for further solver analysis. The measured $3.75\times$ median speedup compares a prediction call with an AC-OPF solve on one CPU setup. Hardware, software, threading, cache reuse, and solver timeouts can affect that comparison. Verification, repairs, and fallback solves should be included in an end-to-end timing test.

Bhan et al.\ tested GridSFM as an AC-OPF starting point after adapting it to individual grids~\cite{bhan2026gridsfm}. On this benchmark, a follow-up study could compare the solver's standard starting point with the released model's predicted voltages and dispatch. Total time, solver success, checked violations, and final cost would be recorded. A repair solve could also be tested by minimizing changes to the prediction while enforcing the original AC equations and operating limits. Each island would require its own power balance and angle reference. Where an island cannot balance within the original limits, measures such as load shedding or generator shutdown would require separate operating assumptions.

No score recalibration, model fine-tuning, or repair method was tested. Future training could account more directly for island structure, the largest bus mismatches, and branch overloads. Score calibration could be tested using outages with independently diagnosed constraints. The repaired voltages and dispatch would still need to be checked against the original network equations and limits.

\section{Conclusion}

On this 500-bus N-1 benchmark, GridSFM predicted generation costs with a mean absolute percentage error below 1\% in the 780 cases with an accepted reference that it also marked feasible. Every one of those predicted operating points failed active and reactive bus balance. At the default threshold, GridSFM also missed 112 of the 114 reference failures. Independent island checks explained 110 of those 114 failures.

The model produces its estimates quickly enough to motivate a test as an AC-OPF starting point. That test would measure total time to a verified solution and retain the original AC constraints. For contingency screening, the results give direct support for checking island capability, bus balance, and branch loading before using the model's output to clear an outage.

\section*{Acknowledgment}

The author used OpenAI ChatGPT for writing assistance and OpenAI Codex for scripting assistance. The author reviewed and verified the final text and takes full responsibility for its accuracy and integrity.

\bibliographystyle{IEEEtran}
\bibliography{gridsfm_references}

\end{document}